\documentclass[journal,twocolumn]{IEEEtran}
\IEEEoverridecommandlockouts

\usepackage{algorithm,algorithmic,amsmath,amssymb,amsthm,bbm,cite,colortbl,enumitem,graphicx,makecell,microtype,multirow,setspace,tabularx,url,xcolor}

\usepackage[USenglish]{babel}
\usepackage{hyperref}
\usepackage[utf8]{inputenc}
\usepackage[T1]{fontenc}

\usepackage[figurename=Fig., labelsep=period, font=footnotesize]{caption}
\newtheorem{theorem}{Theorem}
\usepackage[nolist]{acronym}

\usepackage{tikz,pgfplots}
\usetikzlibrary{arrows, arrows.meta, backgrounds, calc, intersections, fit, decorations.markings, decorations.pathreplacing, positioning, shapes}

\pgfplotsset{compat=newest}

\usepackage{subcaption}

\newcommand{\sgn}{\mathrm{sgn}}

\definecolor{oulu_blue}{HTML}{23408F}
\definecolor{oulu_green}{HTML}{39B54A}

\definecolor{red}{rgb}{1,0,0}
\definecolor{red_magenta}{rgb}{1,0,0.5}
\definecolor{magenta}{rgb}{1,0,1}
\definecolor{blue_magenta}{rgb}{0.5,0,1}
\definecolor{blue}{rgb}{0,0,1}
\definecolor{blue_cyan}{rgb}{0,0.5,1}
\definecolor{cyan}{rgb}{0,1,1}
\definecolor{green_cyan}{rgb}{0,1,0.5}
\definecolor{green}{rgb}{0,1,0}
\definecolor{green_yellow}{rgb}{0.5,1,0}
\definecolor{yellow}{rgb}{1,1,0}
\definecolor{red_yellow}{rgb}{1,0.5,0}
\begin{acronym}[PnP-ADMM]

  \acro{ADC}      {analog-to-digital converter}
  \acro{ADMM}     {alternating direction method of multipliers}
  \acro{AGC}      {automatic gain controller}
  \acro{BLMMSE}   {Bussgang linear minimum mean squared error}
  \acro{DC}       {direct current}
  \acro{DSP}      {digital signal processing}
  \acro{HDR}      {high dynamic range}
  \acro{MIMO}     {multiple-input multiple-output}
  \acro{MMSE}     {minimum mean squared error}
  \acro{MSE}      {mean squared error}
  \acro{OF}       {oversampling factor}
  \acro{OMP}      {orthogonal matching pursuit}
  \acro{OSR}      {oversampling ratio}
  \acro{PnP-ADMM} {plug-and-play alternating direction method of multipliers}
  \acro{SNR}      {signal-to-noise ratio}
  \acro{SQNR}     {signal to quantization noise ratio}
  \acro{SR-ADC}   {self-reset analog-to-digital converter}
  \acro{STFT}     {short-time Fourier transform}
  \acro{UNO}      {unlimited one-bit sampling}
  \acro{USF}      {unlimited sampling framework}
  \acro{HDR}      {high dynamic range}
  \acro{DFT}      {discrete Fourier transform}
  \acro{NMSE}     {normalized mean squared error}

\end{acronym}

\title{One-Bit Modulo Fold-Flag Architecture for Band-Limited Signal Reconstruction}
\author{Arya Arun Nair, Lily Lehtomäki, and Italo Atzeni
\thanks{The authors are with the Centre for Wireless Communications, University of Oulu, Finland (e-mail: \{arya.arunnair, lily.lehtomaki, italo.atzeni\}@oulu.fi). \\ \indent This work was supported by the Research Council of Finland (336449 Profi6, 348396 HIGH-6G, and 369116 6G~Flagship).}}

\begin{document}

\maketitle

\begin{abstract}
One-bit analog-to-digital converters offer hardware simplicity and low power consumption but struggle to resolve signals with a high dynamic range. Modulo sampling addresses this limitation by folding the signal into a reduced range before quantization. However, at one-bit resolution, a sign change may indicate either a fold or an ordinary zero crossing, making fold detection challenging. We propose a one-bit modulo fold-flag architecture that combines a modulo front end, a memoryless one-bit quantizer, and a parallel path that detects each fold and its direction from the inter-sample difference of the analog modulo samples. Using Bernstein's inequality, we derive a sufficient oversampling condition for exact fold detection, which enables signal reconstruction in a single forward pass with the error of a uniform quantizer with step equal to the modulo threshold. This corresponds to an effective resolution of $1 + \log_2(\beta_g/\lambda)$ bits, where $\beta_g$ is the peak signal amplitude and $\lambda$ is the modulo threshold. Numerical results suggest that this condition is conservative, as exact fold detection can be achieved at oversampling ratios below the sufficient bound.
\end{abstract}


\section{Introduction}
\label{sec:Intro}

One-bit \acp{ADC} are attractive for sensing and communications applications, including massive \ac{MIMO}, owing to their low power consumption, hardware simplicity, and ability to support high sampling rates~\cite{MoHeath2015,AtzeniTolli2022}. A conventional one-bit \ac{ADC} retains only the sign of each sample, making it challenging to resolve weak components in signals with a \ac{HDR}~\cite{liu-TC-2023, Feuillen_RadarConf_22}. Nevertheless, under suitable assumptions, amplitude information can be recovered, e.g., by combining one-bit observations across receive channels, as in massive \ac{MIMO}~\cite{AtzeniTolli2022}, or through oversampled one-bit $\Sigma\Delta$ quantization~\cite{Graf-ICASSP_19}.

To address the dynamic range limitation of conventional low-resolution \acp{ADC}, the \ac{USF} applies a modulo operation before sampling, folding the signal into the reduced range $[-\lambda,\lambda)$~\cite{Bhandari-TSP_21}. This operation avoids clipping and spreads the available bits over the reduced range. The modulo samples are then quantized using a low-resolution \ac{ADC}, and the original signal is recovered by determining the number and directions of the folds~\cite{Bhandari-TSP_21}. For band-limited signals, recovery is guaranteed at sampling rates exceeding the Nyquist rate by a factor of $2\pi e$, independently of the signal's dynamic range~\cite{Bhandari-TSP_21}, with later works relaxing this requirement~\cite{Yan2026, Romanov-SPL_19}. However, extending \ac{USF} recovery to one-bit quantization is challenging because fold detection relies on finite differences of the quantized modulo samples, which amplify quantization errors. At one-bit resolution, a sign change may indicate either a fold or an ordinary zero crossing: we refer to this limitation as the \textit{one-bit barrier}.

Several approaches have been proposed to address this barrier. The work in~\cite{Graf-ICASSP_19} employs a one-bit $\Sigma\Delta$ quantizer, whose feedback shapes the quantization error away from the signal band at the cost of high oversampling, in place of a memoryless \ac{ADC}. In~\cite{Eamaz-TSP_24}, each modulo sample is compared with several random thresholds and recovered iteratively before standard \ac{USF} unfolding. Alternatively, the folds can be detected in the analog domain before quantization, which avoids additional feedback, measurements, and iterations at the cost of added hardware. In~\cite{ShahMulletiEldar2024}, the outputs of the two threshold comparators of the proposed modulo \ac{ADC} were combined into a single flag indicating the occurrence of a fold but not its direction. With this flag, unfolding is guaranteed for more than three resolution bits, leaving the one-bit case open~\cite{BernardoShahEldar-TSP_25}. In~\cite{krishna-arXiv_19}, the modulo circuit reported the direction of each fold when resetting its output, but the residual was quantized with multiple bits. It therefore remains an open question whether analog fold information, including fold direction, can overcome the one-bit barrier.

We address this question by exploiting the fact that, with sufficient oversampling, the consecutive samples of the original band-limited signal differ by less than $\lambda$. A single fold shifts the difference between consecutive modulo samples by $\pm 2\lambda$, allowing us to detect the fold before quantization. Our contributions are as follows:
\begin{itemize}[leftmargin=*]
\item We propose a one-bit modulo fold-flag architecture that combines a modulo front end, a memoryless one-bit quantizer, and a parallel analog fold-flag path that identifies both the location and direction of each fold.
\item Using Bernstein's inequality, we derive a sufficient condition for exact fold detection, so that a single forward pass reconstructs the signal with the error of a uniform quantizer of step $\lambda$ (the modulo threshold) over the peak signal range $[-\beta_g,\beta_g]$, corresponding to an effective resolution of $1 + \log_2(\beta_g/\lambda)$ bits. The corresponding sufficient \ac{OSR} grows linearly with $\beta_g/\lambda$, i.e., it doubles for each additional effective bit.
\item Monte Carlo simulations show that, for random band-limited signals with inter-sample variations smaller than the worst-case Bernstein bound, exact fold detection is achieved even at \acp{OSR} below the sufficient \ac{OSR}.
\end{itemize}

\section{Proposed Method}
\label{sec:method}

\subsection{Signal and System Models}

Let $g(t)$ denote a real band-limited signal with maximum frequency $\Omega$~rad/s and peak amplitude bounded as $\|g(t)\|_{\infty} \le \beta_{g}$, with $\| \cdot \|_{\infty} \triangleq \sup_{t \in \mathbb{R}} | \cdot |$. We denote this class of signals by the set $\mathcal{B}_\Omega$. A modulo operator with threshold $\lambda > 0$ folds $g(t)$ into $[-\lambda,\lambda)$, and a sampler with period $T$ yields the analog modulo samples
\begin{align}
   y[k]\triangleq  \mathcal{M}_{\lambda} \big( g[k] \big), \quad k \in \mathbb{Z},
    \label{eq:modulo_out}
\end{align}
with $g[k] \triangleq g(kT)$ and
\begin{align}
\mathcal{M}_{\lambda}(x) \triangleq 2 \lambda \bigg( \mathrm{frac} \bigg( \frac{x}{2 \lambda} + \frac{1}{2} \bigg) - \frac{1}{2} \bigg),
\end{align}
where $\mathrm{frac}(\cdot)$ extracts the fractional part. We focus on the \ac{HDR} regime with $\beta_{g} \gg \lambda$. Let $T_{\textrm{Nyq}} \triangleq \pi/\Omega$ and $\textrm{OSR} \triangleq T_{\textrm{Nyq}}/T = \pi/(\Omega T)$ denote the Nyquist sampling period and \ac{OSR}, respectively.

Each sample satisfies the modular decomposition $y[k] = g[k] - 2 \lambda m[k]$, where $m[k] \in \mathbb{Z}$ is the unique fold count at sample~$k$. Let $\Delta y[k] \triangleq y[k] - y[k-1]$, $\Delta g[k] \triangleq g[k] - g[k-1]$, and $\Delta m[k] \triangleq m[k] - m[k-1]$ denote the inter-sample differences of the modulo samples, original samples, and fold counts, respectively. Hence, the inter-sample difference of the modulo samples can be expressed as
\begin{align}
     \Delta y[k] = \Delta g[k] - 2 \lambda \Delta m[k]. 
     \label{eq:diff_decomp}
\end{align}

\begin{figure}[t]
    \centering
    \begin{tikzpicture}[>=latex, font=\scriptsize,
  block/.style={draw, thin, rectangle, align=center, minimum height=6.5mm, inner sep=0.5mm},
  smallblock/.style={draw, thin, rectangle, minimum width=4mm, minimum height=4mm, inner sep=0pt},
  arrow/.style={->, thin},
  lbl/.style={inner sep=1.5pt}]
\node[block] (modadc) {Modulo\\operator};
\draw[arrow] ($(modadc.west)+(-0.55,0)$) -- node[pos=0.3, above, lbl] {$g(t)$} (modadc.west);
\node[smallblock, right=0.2cm of modadc] (sampler) {$\otimes$};
\node[above=2.5mm of sampler, inner sep=0pt] (comb) {$T$};
\draw[arrow] (comb.south) -- (sampler.north);
\coordinate (split) at ($(sampler.east) + (0.3,0)$);
\node[above right=1pt and 1pt of split, inner sep=0pt] (yk) {$y[k]$};
\node[block, below right=0.5cm and 0.25cm of split] (diff) {Difference};
\node[block, right=0.7cm of diff] (comp) {Window\\comparator\\at $\pm\eta$};
\node[block, right=0.65cm of comp] (fold) {Fold\\accumulator};
\node[block] (onebit) at ($(comp.center)+(0,1.75)$) {One-bit\\quantization};
\node[block] (recon) at (fold |- onebit) {Recon-\\struction};
\draw[arrow] (modadc) -- (sampler);
\draw[thin] (sampler.east) -- (split);
\fill (split) circle (0.6pt);
\draw[arrow] (split) |- node[pos=0.75, above, lbl] {Path A} (onebit.west);
\draw[arrow] (split) |- (diff.west);
\node[above=0pt of diff, lbl] {Path B};
\draw[arrow] (diff.east) -- node[above, lbl] {$\Delta y[k]$} (comp.west);
\draw[arrow] (onebit.east) -- node[pos=0.33, above, lbl] {$q[k]$} (recon.west);
\draw[arrow] (comp.east) -- node[pos=0.38, above, lbl] {$s[k]$} (fold.west);
\draw[arrow] (fold.north) -- node[right, lbl] {$\hat{m}[k]$} (recon.south);
\draw[arrow] (recon.east) -- node[pos=0.82, above, lbl] {$\hat{g}[k]$} ++(0.7,0);
\begin{scope}[on background layer]
\node[draw, dashed, rounded corners=2pt, thin, fit=(modadc) (sampler) (comb), inner sep=1.2mm] (frontend) {};
\node[draw, dashed, rounded corners=2pt, thin, fit=(recon) (fold), inner sep=1.2mm] (digital) {};
\end{scope}
\node[below=1pt of frontend, inner sep=0pt] {Modulo front end};
\node[below=1pt of digital, inner sep=0pt] {Digital reconstruction};
\end{tikzpicture}
    \caption{Proposed one-bit modulo fold-flag architecture: Path~A quantizes the modulo samples and Path~B flags each fold and its direction from the inter-sample difference. }
    \label{fig:pipeline}
\end{figure}
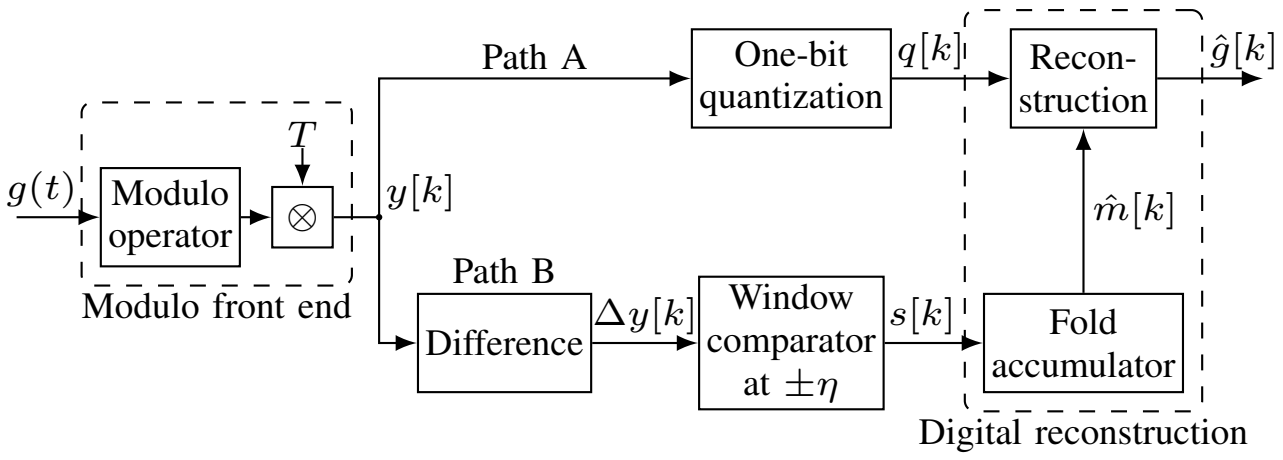

\subsection{One-Bit Modulo Fold-Flag Architecture}
\label{sec: architecture}

Fig.~\ref{fig:pipeline} shows the proposed architecture. In the modulo front end, the modulo operator folds $g(t)$ into $[-\lambda,\lambda)$, and the sampler with period $T$ produces the analog modulo samples $y[k]$ in \eqref{eq:modulo_out}. Then, $y[k]$ feeds two parallel paths, Path~A and Path~B, whose outputs $q[k]$ and $s[k]$ are passed to the digital reconstruction, where a fold accumulator and a reconstruction block yield $\hat{g}[k]$, as described in Section~\ref{sec:reconstruction}.
\begin{itemize}[leftmargin=*]
\item \emph{Path A} applies one-bit quantization to each modulo sample, producing
\begin{align}
    q[k] \triangleq \frac{\lambda}{2}\sgn(y[k]), 
    \label{eq:onebit_q}
\end{align}
where $\sgn (\cdot)$ denotes the sign operator. The choice of $\lambda$ is discussed in Section~\ref{sec:quant_error}.

\item \emph{Path B} keeps the previous sample in the analog domain and computes the inter-sample difference in \eqref{eq:diff_decomp} to capture the magnitude and sign of the jumps needed to detect a fold, unlike existing \ac{USF} recovery methods operating on the quantized samples~\cite{Bhandari-TSP_21, Graf-ICASSP_19, Eamaz-TSP_24}. Then, $\Delta y[k]$ is compared with the thresholds $\pm\eta$ by means of a window comparator, where $\eta$ is chosen to separate smooth inter-sample variations of $g(t)$ from the larger jumps caused by genuine folds. Finally, Path~B outputs the signed fold flag
\begin{align}
s[k] \triangleq
\begin{cases}
 +1 & \textrm{if } \Delta y[k] < -\eta, \\
-1 & \textrm{if } \Delta y[k] > +\eta, \\
0 & \textrm{otherwise}.
\end{cases} \label{eq:dir}
\end{align}
According to \eqref{eq:dir}, when the modulo output reaches $+\lambda$, it jumps down by $2\lambda$, so that $\Delta y[k]$ is close to $-2 \lambda$ and falls below $-\eta$, yielding $s[k] = +1$. Similarly, when it reaches $-\lambda$, it jumps up by $2\lambda$, so that $\Delta y[k]$ exceeds $+\eta$ and yields $s[k] = -1$. Hence, the sign of $\Delta y[k]$ reveals the fold direction without additional resolution. This contrasts with the analog fold flag in~\cite{ShahMulletiEldar2024}, which marks only fold occurrence; unfolding with this flag still requires more than three resolution bits~\cite{BernardoShahEldar-TSP_25}. Moreover, unlike~\cite{krishna-arXiv_19}, which reads the modulo circuit's reset instants, Path~B infers folds from the modulo samples alone and thus supports any modulo front end.
\end{itemize}

Path~B detects folds independently of the output of Path~A. Thus, the quantizer in Path~A can have any resolution, and the two paths can operate at different sampling rates. In particular, if Path~A samples with period $T$ and Path~B with period $T/L$, with integer $L \geq 1$, Path~B achieves exact fold detection provided that the sufficient condition in Theorem~\ref{thm:separation} (see Section~\ref{sec:admissibility}) holds with $T$ replaced by $T/L$. The inter-sample difference of the fold counts $\Delta m[k]$ of Path~A is then given by the sum of the $L$ corresponding flags of Path~B, reducing the \ac{OSR} required for Path~A by a factor of $L$. While higher oversampling factors (i.e., $L > 1$) allow Path~A to operate at a lower sampling rate at the cost of increased analog front-end speed in Path~B, we focus on a one-bit quantizer in Path~A and set $L = 1$ in Path~B, so both paths operate at the same rate.

\subsection{Sufficient Condition for Fold Detection}
\label{sec:admissibility}

Path~B's reliability requires a margin between the largest possible smooth inter-sample variation and the smallest possible fold jump so that a comparator threshold can distinguish between the two. Define $\Delta_{\textrm{max}} \triangleq T \Omega \beta_{g}$. By Bernstein's inequality, the derivative of $g(t) \in \mathcal{B}_{\Omega}$ satisfies $|g'(t)| \le \Omega \beta_{g}$, $\forall t \in \mathbb{R}$. Hence, by the mean value theorem, we have
\begin{align}
    |\Delta g[k]| \le \Delta_{\textrm{max}}.
    \label{eq:bernstein}
\end{align}
Between samples $k-1$ and $k$, three cases can occur:
\begin{itemize}[leftmargin=*]
\item \emph{No fold:} The modulo output follows $g(t)$, which gives $\Delta y[k] = \Delta g[k]$ and
\begin{align}
    |\Delta y[k]| \in \mathcal{Z}_{0} \triangleq [0, \Delta_{\textrm{max}}].
    \label{eq:nofold}
\end{align}
\item \emph{One fold:} The increment and the jump of $2 \lambda$ have opposite signs, which gives $|\Delta y[k]| = 2 \lambda - |\Delta g[k]|$ and
\begin{align}
    |\Delta y[k]| \in \mathcal{Z}_{1} \triangleq [2 \lambda - \Delta_{\textrm{max}}, 2 \lambda).
    \label{eq:foldjump}
\end{align}
\item \emph{Fold and return:} A signal that crosses a fold boundary and returns within the same sampling interval yields $\Delta m[k] = 0$. Since $s[k]$ depends on $g(t)$ only through $\Delta y[k]$, no flag is raised, leaving $m[k]$ and the reconstruction unaffected.
\end{itemize}

The sets $\mathcal{Z}_{0}$ and $\mathcal{Z}_{1}$ are disjoint for $\Delta_{\textrm{max}}<\lambda$, with a gap $(\Delta_{\textrm{max}},2\lambda-\Delta_{\textrm{max}})$ of width $2(\lambda-\Delta_{\textrm{max}})$ centered at $\lambda$. Any threshold placed inside this gap separates smooth signal increments from genuine folds. Building on this, the following theorem provides a sufficient condition for \textit{exact fold detection}, i.e., correctly detecting a fold and identifying its direction.

\begin{theorem}
\label{thm:separation}
Consider $g(t) \in\mathcal{B}_\Omega$ and $y[k]$ defined in \eqref{eq:modulo_out}, and let the threshold $\eta$ lie in the open interval $(\Delta_{\textnormal{max}}, 2 \lambda - \Delta_{\textnormal{max}})$. The condition
\begin{align}
      \Delta_{\textnormal{max}} = T\Omega\beta_g<\lambda
      \label{eq:cond}
\end{align}
guarantees:
(i)~no false fold detections, i.e., $s[k] = 0$ for $\Delta m[k] = 0$;
(ii)~no missed fold detections, i.e., $s[k] = \Delta m[k]$ for $|\Delta m[k]| = 1$; and
(iii)~at most one fold per sampling interval, i.e., $|\Delta m[k]| \leq 1$.
Combining (i)--(iii), we have $s[k] = \Delta m[k]$, $\forall k$.
\end{theorem}

\begin{IEEEproof}
The condition in \eqref{eq:cond} makes $\mathcal{Z}_{0}$ and $\mathcal{Z}_{1}$ disjoint and places $\eta$ strictly between them.
\textit{(i)}~For $\Delta m[k] = 0$, we have $|\Delta y[k]| \leq \Delta_{\textrm{max}} < \eta$ and thus $s[k] = 0$.
\textit{(ii)}~For $|\Delta m[k]| = 1$, we have $|\Delta y[k]| \geq 2 \lambda - \Delta_{\textrm{max}} > \eta$ and thus $s[k] \neq 0$; moreover, for $|\Delta g[k]| \leq \Delta_{\textrm{max}} < 2 \lambda$, $\Delta y[k]$ in \eqref{eq:diff_decomp} has sign opposite to $\Delta m[k]$, which gives $s[k] = \Delta m[k]$.
\textit{(iii)}~For $y[k] \in [-\lambda, \lambda)$, $\forall k$, we have $|\Delta y[k]| < 2 \lambda$: combining this with \eqref{eq:diff_decomp} and \eqref{eq:bernstein}, and using the triangle inequality, we obtain $2 \lambda |\Delta m[k]| = |\Delta g[k] - \Delta y[k]| < \Delta_{\textrm{max}} + 2 \lambda < 3 \lambda$ and thus $|\Delta m[k]| < 3/2$, corresponding to $|\Delta m[k]| \leq 1$ since $\Delta m[k]$ is an integer.
\end{IEEEproof}

The condition in \eqref{eq:cond} can also be expressed as
\begin{align}
    \textrm{OSR}=\frac{\pi}{\Omega T} > \pi\frac{\beta_g}{\lambda},
    \label{eq:osr_bound}
\end{align}
which provides a sufficient \ac{OSR} that grows linearly with the dynamic range $\beta_{g} / \lambda$, as in Itoh's condition for first-order unfolding~\cite{Itoh-AO_82, Bhandari-TSP_21}. Now, let $\delta \geq 0$ denote the largest deviation of a held sample from its ideal value $y[k]$, e.g., due to non-ideal sample-and-hold. Since $\Delta y[k]$ then deviates by at most $2 \delta$, Theorem~\ref{thm:separation} still holds for $2 \delta < \lambda - \Delta_{\textrm{max}}$, i.e., the margin between the modulo threshold and the end of the gap. The remaining margin tolerates comparator offsets.

\subsection{Reconstruction}
\label{sec:reconstruction}

Since $g(t)$ and $g(t) + 2\ell\lambda$, with $\ell \in \mathbb{Z}$, produce the same modulo samples, modulo sampling determines $g(t)$ only up to such an offset~\cite{Bhandari-TSP_21}. As in~\cite{Romanov-SPL_19}, we remove this ambiguity by assuming that acquisition starts at a sample $k_0$ with $|g(k_0T)|<\lambda$, i.e., with $m[k_{0}] = 0$, after which each nonzero flag $s[k]$ increments or decrements the fold count by one. Hence, the fold accumulator estimates the fold count as
\begin{align}
   \hat{m}[k] = \sum_{j = k_{0}+1}^{k} s[j], 
   \label{eq:cumulative_folds}
\end{align}
with $s[j] =\Delta m[j]$, $\forall j$, under Theorem~\ref{thm:separation}, and the reconstruction block outputs
\begin{align}
    \hat{g}[k] = q[k] + 2 \lambda \hat{m}[k]. 
    \label{eq:recon_formula}
\end{align}
Therefore, we have $\hat{m}[k] = \sum_{j = k_{0}+1}^{k} \Delta m[j] = m[k] - m[k_{0}] = m[k]$, with reconstruction error $\hat{g}[k] - g[k] = q[k] - y[k]$. Since $q[k]$ and $y[k]$ have the same sign, with $|y[k]| \le \lambda$, we have $|\hat{g}[k] - g[k]| \le \lambda/2$, $\forall k$. We note that computing \eqref{eq:cumulative_folds} requires one addition per sample, and only the current value of $\hat{m}[k]$ needs to be stored.

\section{One-Bit Quantization Error}
\label{sec:quant_error}

As noted in Section~\ref{sec: architecture}, the quantization levels in Path~A do not affect fold detection. We exploit this freedom to choose the levels that minimize the reconstruction error. An oversampled signal with $\beta_g \gg \lambda$ undergoes many folds over the observation window, resulting in modulo samples $y[k]$ that are approximately uniformly distributed on $[-\lambda,\lambda)$, i.e., $|y[k]|$ is approximately uniform on $[0, \lambda)$, as also observed in~\cite{liu-TC-2023}.
 
For a zero-threshold one-bit quantizer with quantization levels $\pm a$, with $a > 0$, the quantization error $\varepsilon[k] \triangleq q[k] - y[k]$ satisfies $\varepsilon^{2}[k] = (|y[k]| - a)^{2}$. Assuming $|y[k]|$ is uniformly distributed on $[0, \lambda)$, the \ac{MSE} is given~by
\begin{align}
    \mathbb{E} \big[ \varepsilon^{2}[k] \big] = \frac{1}{\lambda} \int_{0}^{\lambda} (x - a)^{2} dx = \frac{\lambda^{2}}{3} - a \lambda + a^{2},
    \label{eq:mse_a}
\end{align}
which is minimized at $a = \lambda / 2$, corresponding to the levels in \eqref{eq:onebit_q} and yielding an \ac{MSE} floor of $\lambda^{2} / 12$. Moreover, under exact fold detection, i.e., $\hat{m}[k] = m[k]$, we have $\hat{g}[k] - g[k] = q[k] - y[k] = \varepsilon[k]$, so quantization is the only source of reconstruction error. Equivalently, since $\hat{g}[k]$ matches a uniform quantizer of step $\lambda$ spanning the full signal range $2\beta_g$, the floor $\lambda^2/12$ equals that of a conventional uniform quantizer with an effective resolution of
\begin{align} \label{eq:b_eff}
    b_{\textnormal{eff}} = \log_2\!\left(\frac{2\beta_g}{\lambda}\right) = 1 + \log_2\!\left(\frac{\beta_g}{\lambda}\right) \ \textrm{[bits]}.
\end{align}
Combining \eqref{eq:b_eff} with~\eqref{eq:osr_bound}, the sufficient \ac{OSR} for exact fold detection becomes $\textrm{OSR} > \frac{\pi}{2}2^{b_{\textnormal{eff}}}$.
More generally, a $b$-bit uniform quantizer in Path~A yields the floor $\lambda^{2}/(3 \times 4^{b})$ and $b_{\textnormal{eff}} = b + \log_2(\beta_g/\lambda)$ effective bits with the same fold flags.

The numerical results in the next section show that the reconstruction \ac{MSE} attains the floor $\lambda^{2} / 12$ predicted for uniformly distributed modulo samples.

\section{Numerical Results} 
\label{sec:results}

\begin{figure}[t]
    \centering

\begin{tikzpicture}

\input{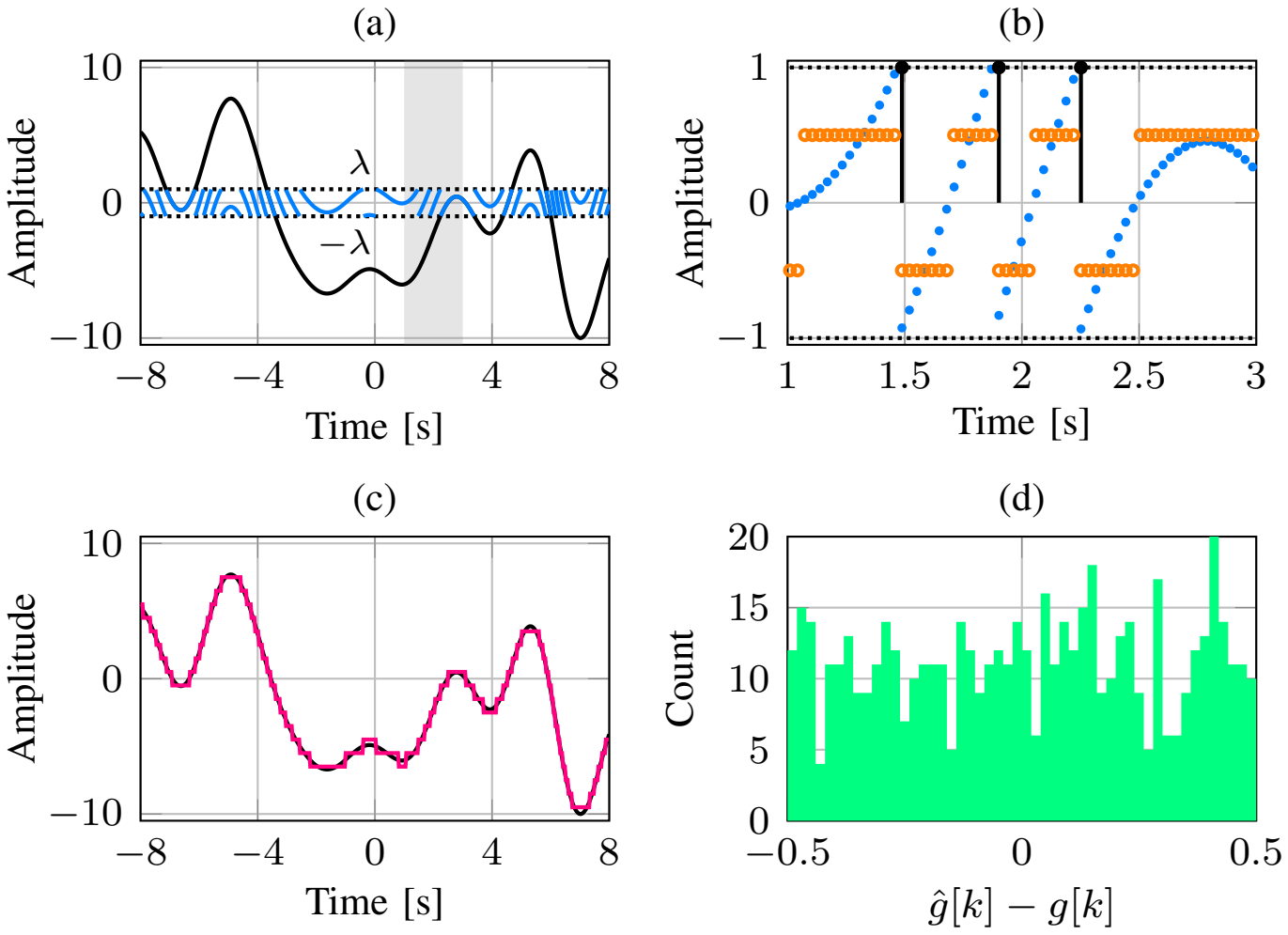}

\pgfplotsset{
  srpanel/.style={
	scale only axis,
	width=3.3cm, height=2cm,
	xlabel near ticks,
	ylabel near ticks,
	label style={font=\footnotesize},
	xlabel style={yshift=3pt},
	ticklabel style={font=\footnotesize},
	legend style={at={(0.98,0.98)}, anchor=north east, font=\scriptsize, inner sep=1pt, fill opacity=0.75, draw opacity=1, text opacity=1},
	legend cell align=left,
	title style={font=\footnotesize, yshift=-2mm},
	grid=major,
	unbounded coords=jump
  }
}

\hspace{-3pt}

\begin{axis}[srpanel, name=a,
	xmin=-8, xmax=8,
	ymin=-10.5, ymax=10.5,
	xtick={-8,-4,...,8},
	ytick={-10,0,10},
	xlabel={Time [s]},
	ylabel={Amplitude},
    ylabel style={yshift=-6pt},
	title={(a)}
]

\addplot [fill=gray, fill opacity=0.2, draw=none]
coordinates {(\srZoomL,-11) (\srZoomL,11) (\srZoomR,11) (\srZoomR,-11)};
\addplot[thick, black, densely dotted]
coordinates {(-8,\srLambda) (8,\srLambda)};
\addplot[thick, black, densely dotted]
coordinates {(-8,-\srLambda) (8,-\srLambda)};
\addplot[thick, black]
table [x=t, y=g] {pgf/sr_a.dat};
\addplot[thick, blue_cyan]
table [x=t, y=ymod] {pgf/sr_a.dat};

\node[black, font=\scriptsize, anchor=east] at (0.5,3) {$\lambda$};
\node[black, font=\scriptsize, anchor=east] at (0.5,-3) {$-\lambda$};

\end{axis}

\hfill

\begin{axis}[srpanel, name=b,
	at={(a.east)}, anchor=west, xshift=1.15cm,
	xmin=\srZoomL, xmax=\srZoomR,
	ymin=-1.05, ymax=1.05,
	ytick={-1,0,1},
	xlabel={Time [s]},
	ylabel={Amplitude},
    ylabel style={yshift=-6pt},
	title={(b)}
]
\addplot[thick, black, densely dotted]
coordinates {(-8,\srLambda) (8,\srLambda)};
\addplot[thick, black, densely dotted]
coordinates {(-8,-\srLambda) (8,-\srLambda)};
\addplot[blue_cyan, thick, only marks, mark=*, mark size=0.5pt]
table [x=t, y=y] {pgf/sr_b_samp.dat};
\addplot[red_yellow, thick, only marks, mark=o, mark size=1pt]
table [x=t, y=q] {pgf/sr_b_samp.dat};
\addplot[thick, black, ycomb, mark=*, mark size=1pt, unbounded coords=discard, y filter/.expression={y==0 ? nan : y}]
table [x=t, y=s] {pgf/sr_b_samp.dat};
\end{axis}

\hspace{-3pt}

\begin{axis}[srpanel, name=c,
	at={(a.south)}, anchor=north, yshift=-1.35cm,
	xmin=-8, xmax=8,
	ymin=-10.5, ymax=10.5,
	xtick={-8,-4,...,8},
	ytick={-10,0,10},
	xlabel={Time [s]},
	ylabel={Amplitude},
    ylabel style={yshift=-6pt},
	title={(c)}
]
\addplot[thick, black]
table [x=t, y=g] {pgf/sr_a.dat};
\addplot[thick, red_magenta]
table [x=t, y=ghat] {pgf/sr_c.dat};
\end{axis}

\hfill

\begin{axis}[srpanel, name=d,
	at={(b.south)}, anchor=north, yshift=-1.35cm,
	xmin=-0.5*\srLambda, xmax=0.5*\srLambda,
	ymin=0, ymax=20,
	xtick={-0.5,0,0.5},
	xlabel={$\hat{g}[k] - g[k]$},
	ylabel={Count},
	title={(d)}
]
\addplot[ybar interval, fill=green_cyan, draw=none]
table [x=edge, y=count] {pgf/sr_d.dat};
\end{axis}

\end{tikzpicture}
    \caption{Example with $\lambda = 1$, $\beta_{g} = 10$, and $\textrm{OSR} = 31.42$: (a) input signal (black) and modulo output (blue); (b) modulo samples (blue), one-bit quantized modulo samples (orange), and fold flags (stems); (c) input signal (black) and reconstruction (red); (d) histogram of the reconstruction error within $\pm \lambda / 2$.}
    \label{fig:study1_pipeline}
\end{figure}

We validate the proposed one-bit modulo fold-flag architecture using Monte Carlo simulations with $10^{3}$ trials. In each trial, we generate $g(t) = c \sum_{l = -9}^{9} a_{l} \mathrm{sinc}^{2} \big( (t - l) / 2 \big)$, with $\mathrm{sinc}(x) \triangleq \sin(\pi x) / (\pi x)$ and independent standard Gaussian coefficients $a_{l}$, where $c$ ensures a peak amplitude of $\beta_{g} = 10$. This signal is band-limited to $\Omega = \pi$~rad/s. We sample it over $|t| \leq 15$~s, so that the signal starts and ends unfolded, and compute the \ac{MSE} across all trials using the samples in $|t| \leq 9$~s, where the signal is sufficiently folded. Unless otherwise stated, we set $\lambda = 1$, $\eta = \lambda$, and $\textrm{OSR} = 31.42$ (i.e., $T = 0.03183$~s), just above the bound in~\eqref{eq:osr_bound}. A trial is considered successful when exact fold detection is achieved, i.e., for $|\hat{g}[k] - g[k]| < \lambda$, $\forall k$. Fig.~\ref{fig:study1_pipeline} shows an example at this operating point, where Path~B achieves exact fold detection, and the reconstruction error lies within $\pm \lambda / 2$.

\begin{figure}[t]
    \centering
\begin{tikzpicture}

\input{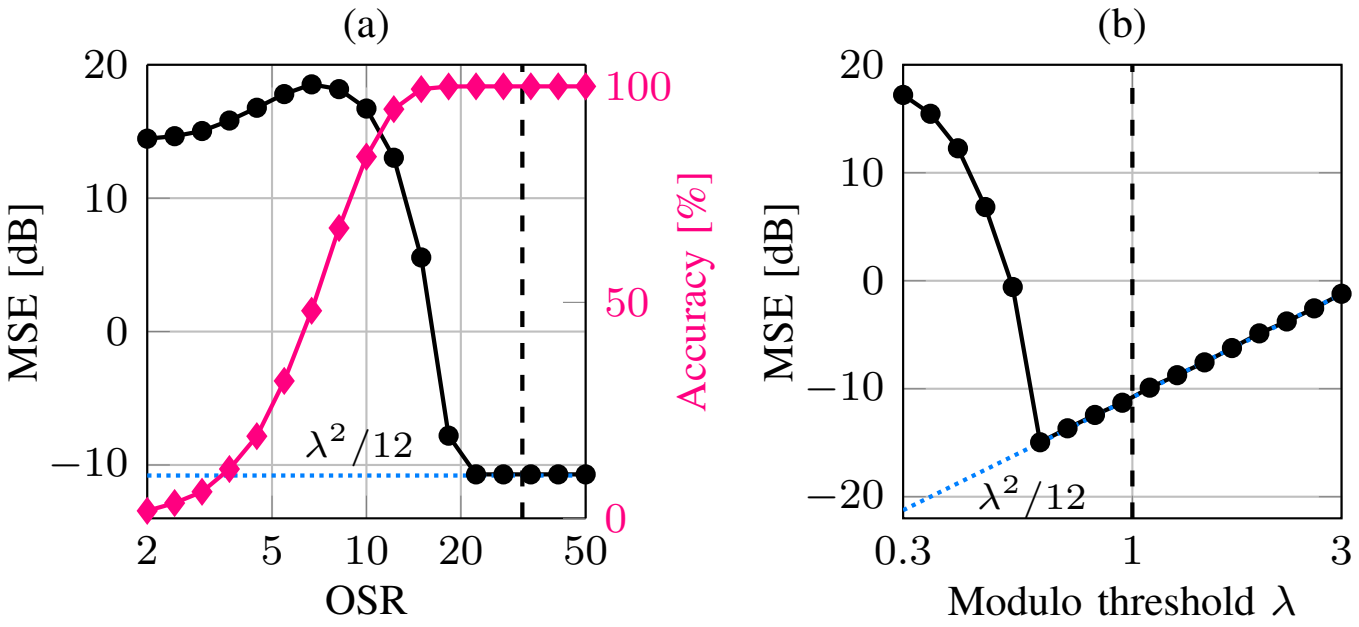}

\pgfplotsset{
  srpanel/.style={
	scale only axis,
	width=3.3cm, height=2cm,
	xlabel near ticks,
	ylabel near ticks,
	label style={font=\footnotesize},
	xlabel style={yshift=3pt},
	ticklabel style={font=\footnotesize},
	legend style={at={(0.98,0.98)}, anchor=north east, font=\scriptsize, inner sep=1pt, fill opacity=0.75, draw opacity=1, text opacity=1},
	legend cell align=left,
	title style={font=\footnotesize, yshift=-2mm},
	grid=major,
	unbounded coords=jump
  },
  perf/.style={srpanel,
	width=2.9cm, height=3cm,
	log ticks with fixed point, /pgf/number format/1000 sep={},
	xminorticks=false
  }
}

\hspace{-3pt}

\begin{semilogxaxis}[perf, name=a,
	xmin=\pfOSRmin, xmax=\pfOSRmax,
	ymin=-14, ymax=20,
	xtick={2,5,10,20,50},
	ytick={-10,0,10,20},
	axis y line*=left,
	xlabel={OSR},
	ylabel={MSE [dB]},
	ylabel style={yshift=-6pt},
	title={(a)}
]
\addplot[thick, black, mark=*, mark size=1.5pt]
table [x=osr, y=msedB] {pgf/perf_osr.dat};
\draw[thick, blue_cyan, densely dotted]
({rel axis cs:0,0}|-{axis cs:\pfOSRmin,\pfThNomdB}) -- ({rel axis cs:1,0}|-{axis cs:\pfOSRmin,\pfThNomdB});
\draw[thick, black, dashed]
({axis cs:\pfOSRbound,0}|-{rel axis cs:0,0}) -- ({axis cs:\pfOSRbound,0}|-{rel axis cs:0,1});

\node[black, font=\scriptsize, anchor=west] at (5.5,-8.5) {$\lambda^{2}/12$};
\end{semilogxaxis}
\begin{semilogxaxis}[perf, grid=none,
	at={(a.south west)}, anchor=south west,
	xmin=\pfOSRmin, xmax=\pfOSRmax,
	ymin=0, ymax=105,
	ytick={0,50,100},
	axis y line*=right, axis x line=none,
	ylabel={Accuracy [\%]},
	ylabel style={red_magenta, yshift=6pt},
	yticklabel style={red_magenta}
]
\addplot[thick, red_magenta, mark=diamond*, mark size=2pt]
table [x=osr, y=acc] {pgf/perf_osr.dat};
\end{semilogxaxis}

\hspace{-2mm}

\begin{semilogxaxis}[perf, name=b,
	at={(a.east)}, anchor=west, xshift=2.3cm,
	xmin=0.3, xmax=3,
	ymin=-22, ymax=20,
	xtick={0.3,1,3},
	ytick={-20,-10,0,10,20},
	xlabel={Modulo threshold $\lambda$},
	ylabel={MSE [dB]},
	ylabel style={yshift=-6pt},
	title={(b)}
]
\addplot[thick, black, mark=*, mark size=1.5pt]
table [x=lambda, y=msedB] {pgf/perf_lambda.dat};
\addplot[thick, blue_cyan, densely dotted]
table [x=lambda, y=theorydB] {pgf/perf_lambda.dat};
\draw[thick, black, dashed]
({axis cs:\pfLamCrit,0}|-{rel axis cs:0,0}) -- ({axis cs:\pfLamCrit,0}|-{rel axis cs:0,1});

\node[black, font=\scriptsize, anchor=west] at (0.4,-20) {$\lambda^{2}/12$};
\end{semilogxaxis}

\end{tikzpicture}
    \caption{(a) \ac{MSE} and fold-detection accuracy (i.e., percentage of correctly detected folds) versus \ac{OSR} with $\lambda = 1$; (b) \ac{MSE} versus modulo threshold $\lambda$ with $\textrm{OSR} = 31.42$. The dashed vertical lines mark the sufficient condition expressed as in~\eqref{eq:osr_bound} for (a) and in~\eqref{eq:cond} for (b).}
    \label{fig:performance}
\end{figure}

Fig.~\ref{fig:performance}(a) shows the \ac{MSE} and fold-detection accuracy (i.e., percentage of correctly detected folds) versus the \ac{OSR}. At low \ac{OSR}, multiple folds can occur per sampling interval, and each detection error leaves a $2 \lambda$ offset on all subsequent samples. For $\textrm{OSR} \geq 22.4$, exact fold detection is achieved in all trials, yielding an \ac{MSE} within $0.1$~dB of the floor $\lambda^{2} / 12$ and an effective resolution of $b_{\textrm{eff}} = 4.3$~bits. Fig.~\ref{fig:performance}(b) shows that, for $\textrm{OSR} = 31.42$, the \ac{MSE} follows this floor for $\lambda \geq 0.62$. Hence, although \eqref{eq:cond} requires $\lambda > T \Omega \beta_{g} \approx 1$, in practice exact fold detection is achieved at smaller $\lambda$ since the inter-sample variations of the generated signals are smaller than the worst-case bound in \eqref{eq:bernstein}. Since the \ac{MSE} floor grows quadratically with $\lambda$, choosing $\lambda$ just above the bound in \eqref{eq:cond} minimizes the \ac{MSE} while guaranteeing exact fold detection for a given \ac{OSR}.

Table~\ref{tab:usf} compares the proposed one-bit modulo fold-flag architecture with standard \ac{USF} recovery~\cite[Alg.~1]{Bhandari-TSP_21} applied to $b$-bit modulo samples, with $b \in \{ 2, 3 \}$. The simulated \ac{OSR} is the lowest tested value above which all trials are successful. The sufficient \ac{OSR} follows from~\eqref{eq:osr_bound} for the proposed architecture and from $\textrm{OSR} \geq \pi e (2 \beta_{g} / \lambda)^{\frac{1}{b - 1}}$ for standard \ac{USF}, based on the conditions underlying~\cite[Thm.~3]{Bhandari-TSP_21}. One-bit \ac{USF} is excluded because standard \ac{USF} requires $b \geq 2$. The proposed architecture requires about half the \ac{OSR} of two-bit \ac{USF}, whereas three-bit \ac{USF} needs a lower \ac{OSR} and attains a lower \ac{MSE} with a higher-resolution quantizer.
\begin{table}[t]
    \footnotesize
    \centering
    \setlength{\tabcolsep}{4pt}
    \begin{tabular}{lcccc}
        \hline
        Method & \makecell{Resolution\\bits $b$} & \makecell{Sufficient\\\acs{OSR}} & \makecell{Simulated\\\acs{OSR}} & \makecell{\acs{MSE}\\{[dB]}} \\
        \hline
        \hline
        Proposed & $1$ & $31.4$ & $22.4$ & $-10.7$ \\
        \acs{USF}~\cite{Bhandari-TSP_21} & $2$ & $170.8$ & $40.9$ & $-16.8$ \\
        \acs{USF}~\cite{Bhandari-TSP_21} & $3$ & $38.2$ & $8.2$ & $-22.8$ \\
        \hline
    \end{tabular}
    \caption{Comparison with standard \ac{USF}~\cite{Bhandari-TSP_21} for $\beta_{g} / \lambda = 10$.}
    \label{tab:usf}
\end{table}

\begin{figure}[t]
    \centering

\begin{tikzpicture}

\input{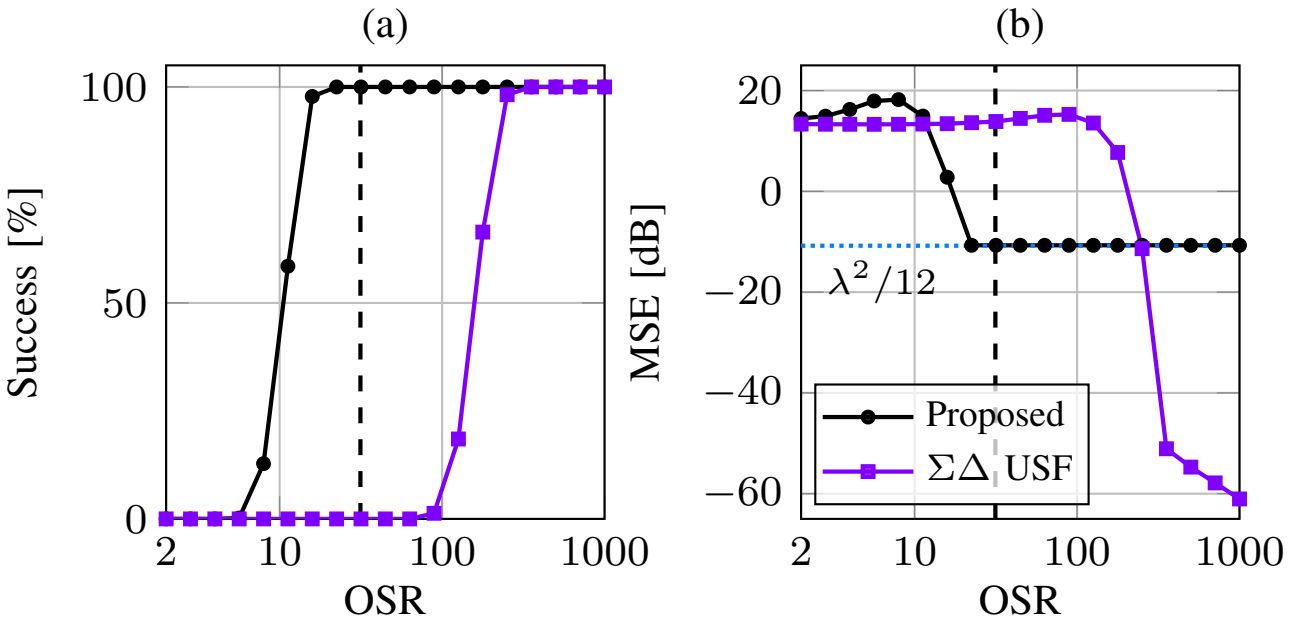}

\pgfplotsset{
  srpanel/.style={
	scale only axis,
	width=2.9cm, height=2cm,
	xlabel near ticks,
	ylabel near ticks,
	label style={font=\footnotesize},
	xlabel style={yshift=3pt},
	ticklabel style={font=\footnotesize},
	legend style={at={(0.98,0.98)}, anchor=north east, font=\scriptsize, inner sep=1pt, fill opacity=0.75, draw opacity=1, text opacity=1},
	legend cell align=left,
	title style={font=\footnotesize, yshift=-2mm},
	grid=major,
	unbounded coords=jump
  },
  cmp/.style={
	srpanel,
	height=3cm,
	log ticks with fixed point, /pgf/number format/1000 sep={},
	xminorticks=false,
	xmin=\cmpOSRmin, xmax=\cmpOSRmax,
	xtick={2,10,100,1000}
  },
  propline/.style={thick, black, mark=*, mark size=1pt},
  sdline/.style={thick, blue_magenta, mark=square*, mark size=1pt}
}
\tikzset{
  refline/.style={thick, black, dashed},
  thline/.style={thick, blue_cyan, densely dotted}
}

\begin{semilogxaxis}[cmp, name=a,
	ymin=0, ymax=105,
	ytick={0,50,100},
	xlabel={OSR},
	ylabel={Success [\%]},
	title={(a)}
]
\addplot[propline] table [x=osr, y=succP]  {pgf/cmp.dat};
\addplot[sdline]   table [x=osr, y=succSD] {pgf/cmp.dat};
\draw[refline] ({axis cs:\cmpBound,1}|-{rel axis cs:0,0}) -- ({axis cs:\cmpBound,1}|-{rel axis cs:0,1});
\end{semilogxaxis}

\begin{semilogxaxis}[cmp, name=b,
	at={(a.east)}, anchor=west, xshift=1.3cm,
	ymin=-65, ymax=25,
	ytick={-60,-40,-20,0,20},
	xlabel={OSR},
	ylabel={MSE [dB]},
	title={(b)},
	legend style={at={(0.03,0.03)}, anchor=south west}
]
\addplot[propline] table [x=osr, y=mseP]  {pgf/cmp.dat};
\addplot[sdline]   table [x=osr, y=mseSD] {pgf/cmp.dat};
\legend{Proposed, $\Sigma\Delta$ USF}
\draw[thline] ({rel axis cs:0,0}|-{axis cs:\cmpOSRmin,\cmpThdB}) -- ({rel axis cs:1,0}|-{axis cs:\cmpOSRmin,\cmpThdB});
\draw[refline] ({axis cs:\cmpBound,1}|-{rel axis cs:0,0}) -- ({axis cs:\cmpBound,1}|-{rel axis cs:0,1});
\node[black, font=\scriptsize, anchor= west] at (axis cs:2.2,-18) {$\lambda^{2}/12$};
\end{semilogxaxis}

\end{tikzpicture}
    \caption{Comparison with one-bit $\Sigma\Delta$ \ac{USF}~\cite[Alg.~1]{Graf-ICASSP_19}: (a) percentage of trials with $|\hat{g}[k] - g[k]| < \lambda$, $\forall k$, versus \ac{OSR}; (b) \ac{MSE} versus \ac{OSR}. The dashed vertical lines mark the sufficient \ac{OSR} of the proposed architecture in \eqref{eq:osr_bound}.}
    \label{fig:sigmadelta}
\end{figure}

Lastly, Fig.~\ref{fig:sigmadelta} provides a comparison with one-bit $\Sigma\Delta$ \ac{USF}~\cite[Alg.~1]{Graf-ICASSP_19}: folds are inferred from the $\Sigma\Delta$-quantized sequence, while feedback shapes the quantization error away from the signal band, allowing low-pass filtering to remove it after unfolding. Its sufficient \ac{OSR} in the considered setting is $2771$~\cite[Eq.~(14)]{Graf-ICASSP_19}. Fig.~\ref{fig:sigmadelta}(a) shows that all trials are successful for $\textrm{OSR} \geq 22.4$ for the proposed architecture and for $\textrm{OSR} \geq 355$ for $\Sigma\Delta$ \ac{USF}. Fig.~\ref{fig:sigmadelta}(b) shows that the \ac{MSE} of the proposed architecture reaches the floor $\lambda^{2} / 12$, while the \ac{MSE} of one-bit $\Sigma\Delta$ decreases with the \ac{OSR} and falls below this floor at approximately $\textrm{OSR} = 250$. Hence, the proposed one-bit modulo fold-flag architecture is preferable at moderate \ac{OSR}, whereas $\Sigma\Delta$ \ac{USF} attains a lower \ac{MSE} at high \ac{OSR}.

\section{Conclusion} \label{sec:Conclusion}

We proposed a one-bit modulo fold-flag architecture combining a modulo front end, a memoryless one-bit quantizer, and a parallel path that detects each fold and its direction from the inter-sample difference of the analog modulo samples. We derived a sufficient oversampling condition for exact fold detection, under which the reconstruction error matches that of a uniform quantizer with step equal to the modulo threshold. Monte Carlo simulations showed that exact fold detection is achieved well below the sufficient \ac{OSR} bound and at about half the \ac{OSR} required by two-bit \ac{USF}, although the bound grows linearly with dynamic range. Future work will focus on relaxing this bound, reducing the required \ac{OSR}, and accounting for analog impairments and unknown initial fold count.

\addcontentsline{toc}{chapter}{References}
\bibliographystyle{IEEEtran}
\bibliography{refs_abbr,refs}

@article{MoHeath2015,
  author  = {J. Mo and R. W. Heath},
  title   = {Capacity analysis of one-bit quantized {MIMO} systems with transmitter channel state information},
  journal = J_IEEE_TSP,
  volume  = {63},
  number  = {20},
  pages   = {5498--5512},
  year    = {2015},
  doi     = {10.1109/TSP.2015.2455527}}

@article{AtzeniTolli2022,
  author  = {I. Atzeni and A. T{\"o}lli},
  title   = {Channel estimation and data detection analysis of massive {MIMO} with 1-bit {ADCs}},
  journal = J_IEEE_TWC,
  volume  = {21},
  number  = {6},
  pages   = {3850--3867},
  year    = {2022},
  doi     = {10.1109/TWC.2021.3126555}}

@article{Bhandari-TSP_21,
  author  = {A. Bhandari and F. Krahmer and R. Raskar},
  title   = {On unlimited sampling and reconstruction},
  journal = J_IEEE_TSP,
  volume  = {69},
  pages   = {3827--3839},
  year    = {2021},
  doi     = {10.1109/TSP.2020.3041955}}

@article{Romanov-SPL_19,
  author  = {E. Romanov and O. Ordentlich},
  title   = {Above the {Nyquist} rate, modulo folding does not hurt},
  journal = L_IEEE_SPL,
  volume  = {26},
  number  = {8},
  pages   = {1167--1171},
  year    = {2019},
  doi     = {10.1109/LSP.2019.2923835}}

@article{Yan2026,
  author  = {W. Yan and Z. Li and L. Gan and H. Liu and G. Li},
  title   = {Difference-based recovery for modulo sampling: {Tightened} bounds and robustness guarantees},
  journal = J_IEEE_TSP,
  volume  = {74},
  pages   = {2145--2158},
  year    = {2026},
  doi     = {10.1109/TSP.2026.3696002}}

@article{liu-TC-2023,
  author  = {Z. Liu and A. Bhandari and B. Clerckx},
  title   = {$\lambda$-{MIMO}: {Massive} {MIMO} via modulo sampling},
  journal = J_IEEE_TC,
  volume  = {71},
  number  = {11},
  pages   = {6301--6315},
  year    = {2023},
  doi     = {10.1109/TCOMM.2023.3305528}}

@inproceedings{Graf-ICASSP_19,
  author    = {O. Graf and A. Bhandari and F. Krahmer},
  title     = {One-bit unlimited sampling},
  booktitle = C_IEEE_ICASSP,
  year      = {2019},
  doi       = {10.1109/ICASSP.2019.8683341}}

@article{Eamaz-TSP_24,
  author  = {A. Eamaz and K. V. Mishra and F. Yeganegi and M. Soltanalian},
  title   = {{UNO}: {Unlimited} sampling meets one-bit quantization},
  journal = J_IEEE_TSP,
  volume  = {72},
  pages   = {997--1014},
  year    = {2024},
  doi     = {10.1109/TSP.2024.3356253}}

@article{BernardoShahEldar-TSP_25,
  author  = {N. I. Bernardo and S. B. Shah and Y. C. Eldar},
  title   = {Modulo sampling: {Performance} guarantees in the presence of quantization},
  journal = J_IEEE_TSP,
  volume  = {73},
  pages   = {3829--3842},
  year    = {2025},
  doi     = {10.1109/TSP.2025.3598420}}

@misc{ShahMulletiEldar2024,
  author       = {S. B. Shah and S. Mulleti and Y. C. Eldar},
  title        = {Compressed sensing based residual recovery algorithms and hardware for modulo sampling},
  year         = {2024},
  eprint       = {2412.12724},
  archivePrefix = {arXiv},
  url          = {https://arxiv.org/abs/2412.12724}}

@misc{krishna-arXiv_19,
  author       = {A. Krishna and S. Rudresh and V. Shaw and H. R. Sabbella and C. S. Seelamantula and C. S. Thakur},
  title        = {Unlimited dynamic range analog-to-digital conversion},
  year         = {2019},
  eprint       = {1911.09371},
  archivePrefix = {arXiv},
  url          = {https://arxiv.org/abs/1911.09371}}

@inproceedings{Feuillen_RadarConf_22,
  author    = {T. Feuillen and M. Alaee-Kerahroodi and A. Bhandari and B. {Shankar M. R.} and B. Ottersten},
  title     = {Unlimited sampling for {FMCW} radars: {A} proof of concept},
  booktitle = {Proc. IEEE Radar Conf. (RadarConf)},
  year      = {2022},
  doi       = {10.1109/RadarConf2248738.2022.9764291}}

@article{Itoh-AO_82,
  author  = {K. Itoh},
  title   = {Analysis of the phase unwrapping algorithm},
  journal = {Appl. Opt.},
  volume  = {21},
  number  = {14},
  pages   = {2470},
  year    = {1982},
  doi     = {10.1364/AO.21.002470}}

@STRING{J_IEEE_TC      		= "IEEE Trans. Commun."}

@STRING{J_IEEE_TSP			= "IEEE Trans. Signal Process."}

@STRING{J_IEEE_TWC			= "IEEE Trans. Wireless Commun."}

@STRING{L_IEEE_SPL			= "IEEE Signal Process. Lett."}

@STRING{C_IEEE_ICASSP		= "Proc. IEEE Int. Conf. Acoust., Speech, and Signal Process. (ICASSP)"}

\end{document}